\documentclass[aps,prb,superscriptaddress,reprint,twocolumn,longbibliography]{revtex4-2}
\usepackage{bm,amsmath,amsfonts,amssymb}
\usepackage{xcolor}
\usepackage{siunitx}
\usepackage{graphicx}
\usepackage{txfonts}

\usepackage[bookmarks=false,colorlinks=true,urlcolor=blue,citecolor=blue,linkcolor=blue,breaklinks=true]{hyperref}

\graphicspath{{figs/}}

\begin{document}

\title{Spin and orbital Hall effects in the two-dimensional metallic delafossite PtCoO$_2$}

\author{Sota Kitamura}
\affiliation{Department of Physics, Kyoto University, Kyoto, 606-8502, Japan}

\author{Hidetomo Usui}
\affiliation{Department of Engineering Science, The University of Electro-Communications, Tokyo, 182-8585, Japan}

\author{Robert-Jan Slager}
\affiliation{Department of Physics and Astronomy, The University of Manchester, Oxford Road, Manchester M13 9PL, United Kingdom}

\author{Adrien Bouhon}
\affiliation{Nordita, Stockholm University and KTH Royal Institute of Technology, Hannes Alfv\'ens v\"ag 12, SE-106 91 Stockholm, Sweden}

\author{Fei Sun}
\affiliation{Max-Planck-Institut f\"ur Chemische Physik fester Stoffe, N\"othnitzer Stra{\ss}e 40, 01187 Dresden, Germany}

\author{Egor Kiselev}
\affiliation{Max-Planck-Institut f\"ur Physik komplexer Systeme, N\"othnitzer Stra{\ss}e 38, 01187 Dresden, Germany}

\author{Veronika Sunko}
\affiliation{Institute of Science and Technology Austria, Am Campus 1, 3400 Klosterneuburg, Austria}

\author{Helge Rosner}
\affiliation{Max-Planck-Institut f\"ur Chemische Physik fester Stoffe, N\"othnitzer Stra{\ss}e 40, 01187 Dresden, Germany}

\author{Philip D. C. King}
\affiliation{SUPA, School of Physics and Astronomy, University of St Andrews, St Andrews KY16 9SS, United Kingdom}

\author{Joseph Orenstein}
\affiliation{Department of Physics, University of California, Berkeley, CA}

\author{Roderich Moessner}
\affiliation{Max-Planck-Institut f\"ur Physik komplexer Systeme, N\"othnitzer Stra{\ss}e 38, 01187 Dresden, Germany}

\author{Andrew P. Mackenzie}
\affiliation{Max-Planck-Institut f\"ur Chemische Physik fester Stoffe, N\"othnitzer Stra{\ss}e 40, 01187 Dresden, Germany}
\affiliation{SUPA, School of Physics and Astronomy, University of St Andrews, St Andrews KY16 9SS, United Kingdom}

\author{Kazuhiko Kuroki}
\affiliation{Department of Physics, Osaka University, 1-1 Machikaneyama-cho, Toyonaka, Osaka, 560-0043, Japan}

\author{Takashi Oka}
\affiliation{The Institute for Solid State Physics, The University of Tokyo, 5-1-5 Kashiwanoha, Kashiwa, Chiba 277-8581, Japan}

\begin{abstract}
Metallic delafossites are known for their exceptionally high electrical conductivity and apparently simple electronic structure.  Here we study the intrinsic spin and orbital Hall effects in PtCoO$_2$ using a multiorbital tight-binding model derived from first-principles calculations.  Despite its single Fermi surface, PtCoO$_2$ retains a pronounced multiorbital character and hosts symmetry-related tilted type-II Dirac crossings immediately below the Fermi energy in the absence of spin--orbit coupling.  The strong atomic spin--orbit coupling of Pt gaps these crossings and generates large spin and orbital Berry curvatures in their vicinity, from which we calculate the intrinsic spin and orbital Hall conductivities.  We further show that the Fermi-surface states are nearly eigenstates of an approximate basal mirror operation and carry correlated mirror, spin, and orbital polarizations.  This structure suppresses transitions between the two mirror sectors under mirror-preserving scattering and may allow long spin and orbital polarization lifetimes despite the strong spin--orbit coupling.
\end{abstract}

\maketitle

\section{Introduction}

Delafossite oxides, with the chemical formula $AB$O$_2$, 
consist of alternating triangular layers of linearly coordinated $A$ ions and layers of edge-sharing $B$O$_6$ octahedra [Fig.~\ref{fig:es}(a)].  
Depending on the constituent elements, this broad family includes insulators, semiconductors, magnetic materials, and metals.  
Among them, PdCoO$_2$, PtCoO$_2$, and PdCrO$_2$ are known as 
highly conducting layered metals \cite{Shannon1971,Shannon1971-2,Shannon1971-3,Daou2017,MackenzieReview}.
In metallic delafossites, in-plane conduction is carried mainly by the triangular Pd or Pt layers, 
which are only weakly coupled electronically to the adjacent oxide layers.  
Their electronic transport is consequently strongly two-dimensional, and the Fermi level is crossed by essentially a single conduction band.  
PdCrO$_2$ combines itinerant carriers with localized magnetism in the Cr layers, 
whereas the nonmagnetic compounds PdCoO$_2$ and PtCoO$_2$ are regarded as ultrapure two-dimensional metals 
with a simple Fermi surface \cite{Eyert2008,Kushwaha2015,MackenzieReview,Sunko2020,Sunko2020b,Zhang2024}.

The most prominent property of PdCoO$_2$ and PtCoO$_2$ is their exceptionally low in-plane resistivity 
and long mean free path for oxides \cite{Hicks2012,Kushwaha2015}.  
Their high conductivity has enabled studies of ballistic electron focusing \cite{Bachmann2019}, 
size-dependent and hydrodynamic electron flow \cite{Mollaac8385,McGuinness2021,Zhakina2023}, phonon-drag thermopower \cite{Daou2015}, 
strongly anisotropic magnetotransport \cite{Takatsu2013,Nandi2018,Putzke2020,Bachmann2022,Moravec2026} and non-local electrodynamics \cite{Baker2024} that are difficult to access in ordinary metals. 
Metallic delafossites have thereby become representative systems for investigating extremely clean, 
quasi-two-dimensional charge transport \cite{MackenzieReview}.
For PtCoO$_2$, angle-resolved photoemission spectroscopy, first-principles calculations and quantum oscillation measurements have established 
a single hexagonal Fermi surface with weak electronic correlations \cite{Kushwaha2015,Arnold2020}.  
This simple Fermi surface naturally suggests a single-band description in terms of a Pt $d_{3z^2-r^2}$ hole moving on a triangular lattice, 
and the high conductivity of the metallic delafossites has commonly been discussed on the basis of 
this nearly free-electron-like band structure \cite{Seshadri1998,Eyert2008}.

However, as we showed in Ref.~\cite{Usui2018}, the Fermi-surface wave functions of PtCoO$_2$ exhibit 
strong orbital--momentum locking and retain an essential multiorbital character despite the presence of only a single Fermi surface.
This result suggests that the multiorbital nature of PtCoO$_2$ may give rise to transport functions beyond its high electrical conductivity.  
In particular, combined with the strong SOC of Pt, the geometrical structure encoded in these multiorbital wave functions may generate 
spin and orbital Hall currents \cite{Murakami1348,Sinova04,PhysRevLett.100.096401,Tanaka2008}.  
This possibility motivates us to examine metallic delafossites, which have not conventionally been considered in this context, 
as candidate materials for spintronics and orbitronics.

In this work, we show that PtCoO$_2$ possesses two properties favorable for angular-momentum transport.  
First, by examining the electronic structure with SOC switched off, 
we find six Dirac crossings hidden immediately below the Fermi energy.  
Restoring the strong SOC of Pt opens gaps at these crossings and produces large spin and orbital Berry curvatures in their vicinity.  
We calculate the intrinsic spin and orbital Hall responses and examine how their momentum-space structures reflect the SOC-gapped Dirac crossings.
Second, the Fermi-surface states are extremely close to eigenstates of a basal mirror operation (of the Pt plane) that is not a symmetry of the full crystal structure.  
The corresponding mirror eigenvalue is strongly correlated with the spin and orbital polarizations.  
This approximate symmetry suppresses transitions between the two mirror sectors under mirror-preserving scattering and 
may therefore allow the spin and orbital polarizations to remain long-lived despite the strong SOC.

These results demonstrate that metallic delafossites, previously studied primarily for their exceptionally high electrical conductivity, 
can combine the generation of spin and orbital Hall currents with the long-distance transport of angular momentum.  
Starting from PtCoO$_2$, they open a route toward considering the delafossite family as a material platform for spintronics and orbitronics.

\section{Electronic structure}

\begin{figure}[t]
\centering
\includegraphics[width=.48\textwidth]{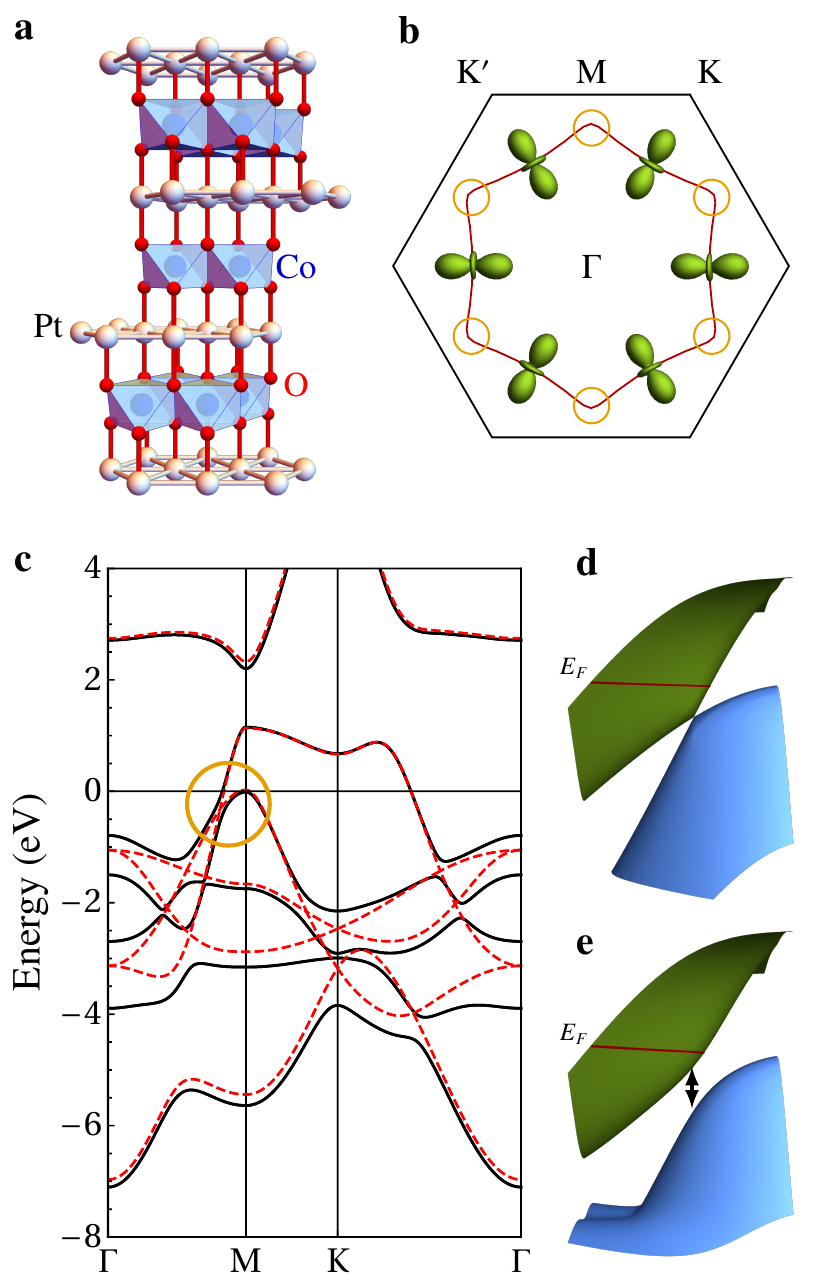}
\caption{
Electronic structure of PtCoO$_2$.
(a) Crystal structure.
(b) Hexagonally warped Fermi surface (red curve) and representative orbital eigenfunctions (green).
(c) Band structure along high-symmetry lines with (solid) and without (dashed) SOC.
(d),(e) Tilted Dirac crossing before and after the inclusion of SOC; its location is indicated by the circles in (b) and (c).
}
\label{fig:es}
\end{figure}

We calculate the electronic structure of PtCoO$_2$ using the experimentally reported crystal structure adopted in Ref.~\cite{Eyert2008}.  The first-principles calculation is performed within the full-potential linearized augmented-plane-wave method as implemented in the WIEN2K package \cite{Wien2k}, using the Perdew--Burke--Ernzerhof generalized-gradient approximation for the exchange-correlation functional \cite{PBE}.  Relativistic effects are included within the scalar-relativistic approximation at this stage.  We set $RK_{\mathrm{max}}=8$ and use 1,000 $k$ points for the self-consistent calculation.

From the resulting first-principles bands, we construct nine maximally localized Wannier orbitals corresponding to the Pt $6s$, three $6p$, and five $5d$ orbitals using Wannier90 and Wien2Wannier \cite{Wannier,Wannier-2,w2w}.  The resulting two-dimensional tight-binding model captures the Pt-dominated in-plane electronic structure relevant to the Fermi surface and transport.  SOC, which is absent from the scalar-relativistic Wannier Hamiltonian, is subsequently introduced as the on-site term $H_{\mathrm{SO}}=\lambda\bm{L}\cdot\bm{S}$.  We determine $\lambda$ by reproducing the level splitting at the $\Gamma$ point in the fully relativistic first-principles calculation, obtaining $\lambda\simeq\SI{0.55}{\eV}$, consistent with theoretical estimates for the Pt atom \cite{Montalti2006,Kota2012}.

In a formal ionic description, the valence configurations are Pt$^{1+}$ with $5d^9$ and Co$^{3+}$ with $3d^6$.  Since Co$^{3+}$ forms a low-spin closed shell and the CoO$_2$ layers are insulating, the simplest low-energy description is a Pt-derived $d_{3z^2-r^2}$ hole moving on the triangular Pt lattice \cite{Seshadri1998,Eyert2008}.  The observation of a single hexagonally warped cylindrical Fermi surface appears, at first sight, to support this picture \cite{Kushwaha2015}.

The calculated wave functions on the Fermi surface, however, reveal a substantially richer orbital structure [Fig.~\ref{fig:es}(b)].  The orbital character is not simply $d_{3z^2-r^2}$, but changes strongly along the Fermi surface.  In particular, the dominant $d$-orbital lobes lie within the $xy$ plane, become locally similar to $d_{3x^2-r^2}$-type orbitals, and align approximately perpendicular to the sides of the hexagonal Fermi surface.  This orbital--momentum locking cannot arise in a single-orbital triangular-lattice model and reflects the essential multiorbital character hidden behind the single Fermi surface.  As discussed in Ref.~\cite{Usui2018}, this wave-function structure may also contribute to the suppression of impurity scattering.

Another remarkable feature becomes apparent when SOC is switched off.  The band structures with and without SOC are compared in Fig.~\ref{fig:es}(c), revealing strongly tilted two-dimensional Dirac crossings immediately below the Fermi energy.  These crossings occur in opposite pairs on the three mirror-invariant $\Gamma$--M lines, giving six symmetry-related copies around the hexagonal Fermi surface; one of them is enlarged in Fig.~\ref{fig:es}(d).  Their tilt is sufficiently strong that the electron pockets (which would enclose the Dirac point in the untilted case) are absorbed into the larger Fermi surface, placing them in the type-II Dirac-fermion regime \cite{Soluyanov:cn}.

In the absence of SOC, the crossing bands have different eigenvalues under the vertical mirror symmetry and therefore cannot hybridize on the $\Gamma$--M lines.  A symmetry-preserving perturbation may shift the crossings along these lines but cannot gap them unless symmetry-related copies are brought together and annihilated.  Once SOC is included, states with the same spinful mirror eigenvalue can hybridize, and the crossings are no longer protected.  The strong atomic SOC of Pt opens a gap of approximately $\SI{0.43}{\eV}$, as shown in Fig.~\ref{fig:es}(e), consistent with the scale observed by ARPES \cite{Sunko:td}.  Although this large gap washes out the conical dispersion, the underlying Dirac crossings leave pronounced signatures in the geometrical and transport properties discussed in the next section.

Thus, despite its single and apparently simple Fermi surface, PtCoO$_2$ cannot be regarded as a free-electron-like, single-orbital metal on a triangular lattice.  It should instead be viewed as an intrinsically multiorbital system whose low-energy wave functions possess a geometrical internal structure rooted in the orbital degrees of freedom.

\section{Spin and orbital Hall transport}

\begin{figure}[t]
\centering
\includegraphics[width=\linewidth]{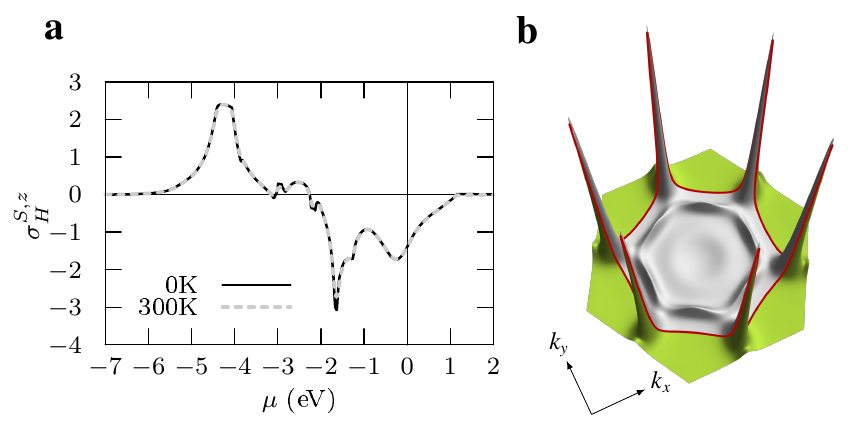}
\caption{
Intrinsic spin Hall effect in PtCoO$_2$.
(a) Spin Hall conductivity per Pt layer, in units of $e/2\pi$, as a function of the chemical potential $\mu$.
(b) Momentum-resolved spin Hall response of the band forming the Fermi surface. The 3D surface is colored white and green for the occupied and unoccupied states, respectively, and the red curve indicates the Fermi surface separating them.
}
\label{fig:she}
\end{figure}

\begin{figure}[t]
\centering
\includegraphics[width=\linewidth]{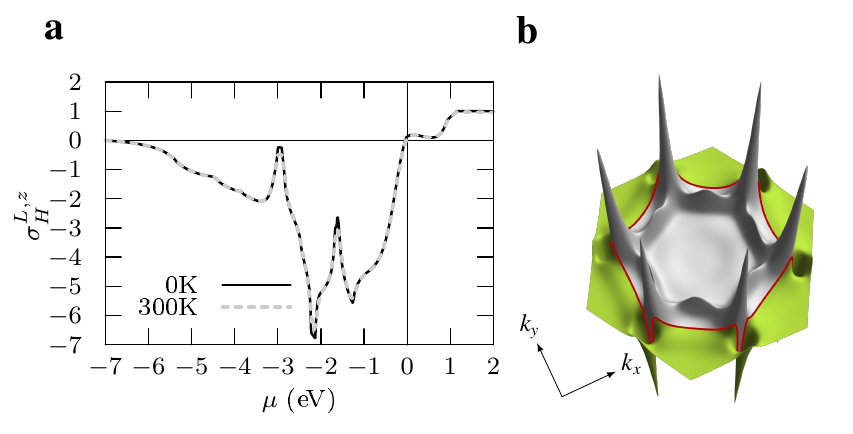}
\caption{
Intrinsic orbital Hall effect in PtCoO$_2$.
(a) Orbital Hall conductivity per Pt layer, in units of $e/2\pi$, as a function of the chemical potential $\mu$.
(b) Momentum-resolved orbital Hall response of the band forming the Fermi surface. The 3D surface is colored white and green for the occupied and unoccupied states, respectively, and the red curve indicates the Fermi surface separating them.
}
\label{fig:ohe}
\end{figure}

The SOC-gapped Dirac crossings identified above are generally accompanied by enhanced Berry curvature and can therefore produce substantial transverse transport responses.  PtCoO$_2$ preserves both spatial inversion and time-reversal symmetries, so that the charge Hall response vanishes and the bands remain Kramers degenerate.  These symmetries, however, do not prohibit spin or orbital Hall responses.  The multiorbital wave functions and SOC-induced gaps identified above thus motivate us to examine the intrinsic spin and orbital Hall effects in PtCoO$_2$.

We first calculate the intrinsic spin Hall conductivity $\sigma^{S,z}_{H}=(\sigma^{S,z}_{xy}-\sigma^{S,z}_{yx})/2$ using the Kubo formula \cite{PhysRevLett.100.096401},
\begin{gather}
\sigma^{S,z}_{H}=\frac{e}{\hbar}\sum_{n\bm{k}}\Omega^{S,z}_n(\bm{k})
f_{\mathrm{FD}}(\varepsilon_{\bm{k}n}-\mu),
\label{eq:SHE1}\\
\Omega^{S,z}_n(\bm{k})=\sum_{m\ne n}\frac{\operatorname{Im}\!\left[
\langle \bm{k}n|j^{S,z}_x|\bm{k}m\rangle
\langle \bm{k}m|v_y|\bm{k}n\rangle-(x\leftrightarrow y)
\right]}{(\varepsilon_{\bm{k}n}-\varepsilon_{\bm{k}m})^2},
\label{eq:SHE2}
\end{gather}
where $\bm{v}$ is the velocity operator, $j_\alpha^{S,z}=\{v_\alpha,S_z\}/2$ is the spin-current operator, and $f_{\mathrm{FD}}$ is the Fermi--Dirac distribution.  Figure~\ref{fig:she}(a) shows the resulting spin Hall conductivity per Pt layer as a function of the chemical potential.  It is convenient to interpret this dependence in a hole picture starting from a fully occupied Fermi-surface band: the Hall response vanishes when this band is completely filled, at $\mu\sim\SI{1}{\eV}$, and increases rapidly as the chemical potential is lowered.

The momentum-resolved spin Berry curvature $\Omega^{S,z}_n(\bm{k})$ shown in Fig.~\ref{fig:she}(b) exhibits sharp peaks around the six SOC-gapped Dirac crossings, and the Fermi surface passes through these regions of large response.  Consequently, we obtain a large spin Hall conductivity, as shown in Fig.~\ref{fig:she}(a).  Expressed as a three-dimensional bulk conductivity, the calculated value is approximately $450(\hbar/e)\si{(\ohm\cm)^{-1}}$, exceeding the measured value of approximately $330(\hbar/e)\si{(\ohm\cm)^{-1}}$ in fcc Pt, a canonical material with a large intrinsic spin Hall effect \cite{PhysRevLett.99.226604}.  The calculated response is also only weakly temperature dependent and is expected to persist up to room temperature, because the Fermi-surface band is well separated from the lower occupied bands and interband cancellation in Eq.~(\ref{eq:SHE1}) is weak.

Because the large spin Berry curvature around the gapped Dirac crossings originates from the orbital texture, the same electronic structure is also expected to generate an orbital Hall response.  We therefore calculate the intrinsic orbital Hall conductivity using the same Kubo formalism, replacing the spin-current operator with the orbital-current operator $j_\alpha^{L,z}=\{v_\alpha,L_z\}/2$.  We approximate $L_z$ by the on-site atomic orbital-angular-momentum operator, treating each Pt-centered Wannier orbital as the corresponding atomic $s$, $p$, or $d$ orbital.

The momentum-resolved orbital Berry curvature shown in Fig.~\ref{fig:ohe}(b) also exhibits sharp features around the six gapped Dirac crossings.  Unlike the spin Berry curvature, however, it forms a dipolar pattern with positive and negative contributions on opposite sides of each crossing.  The orbital Berry curvature remains large near the Fermi surface, whereas the total intrinsic orbital Hall conductivity obtained by summing over all occupied states is small at the stoichiometric chemical potential [Fig.~\ref{fig:ohe}(a)].

The small total conductivity therefore does not imply a weak orbital Hall activity at the Fermi surface.  Doping or interfacial charge transfer could shift the chemical potential and produce a larger intrinsic response.  The large momentum-resolved response on the Fermi surface also leaves open the possibility of large additional contributions from extrinsic scattering processes not included in the present calculation \footnote{Recently, a fascinating observation of a very large charge-to-angular momentum conversion attributed to the Spin Hall effect has been reported in a relative of delafossite PtCoO$_2$ in which inversion symmetry is broken \cite{Ji2026}.  First-principles calculations reported in that paper give a band structure that, in contrast to that reported here, does not agree with experiment.  Their resultant findings for the Hall conductivity in delafossite PtCoO$_2$, which differ from ours by approximately an order of magnitude,  should therefore be treated with caution.}.

\section{Role of approximate symmetry in relaxation process}

For spintronic applications, it is important for the material to have a long spin relaxation time so that the spin current is well preserved \cite{Zutic2004}.  A long spin relaxation time is also important for detecting the spin Hall signal through spin accumulation at a sample boundary.  With its extremely long mean free path, PtCoO$_2$ is already advantageous in this respect \cite{Usui2018}.

Spin relaxation in metals is commonly described by the Elliott--Yafet (EY) and D'yakonov--Perel (DP) mechanisms.  In the EY mechanism, SOC admixes opposite-spin components into the Bloch states, and spin relaxation accompanies impurity or phonon scattering \cite{Elliott1954,Yafet1963,Zutic2004}.  The spin-relaxation time is therefore proportional to the momentum-relaxation time.  By contrast, the DP mechanism requires broken inversion symmetry and originates from spin precession due to Rashba or Dresselhaus SOC; its spin-relaxation time is inversely proportional to the momentum-relaxation time \cite{Dyakonov1972,Zutic2004}.
Since the present system is inversion symmetric, the DP mechanism is absent.  Thus, spin relaxation mainly occurs through the EY mechanism, accompanied by impurity and phonon scattering.  The extremely long momentum-relaxation time of metallic delafossites is therefore favorable for preserving the spin polarization.

On the other hand, the strong SOC of Pt is unfavorable for maintaining spin coherence because it increases the probability of spin-flip scattering.  As we show below, however, both the spin and orbital relaxation times in PtCoO$_2$ may be much longer than normally expected.

\begin{figure}[t]
\centering
\includegraphics[width=\linewidth]{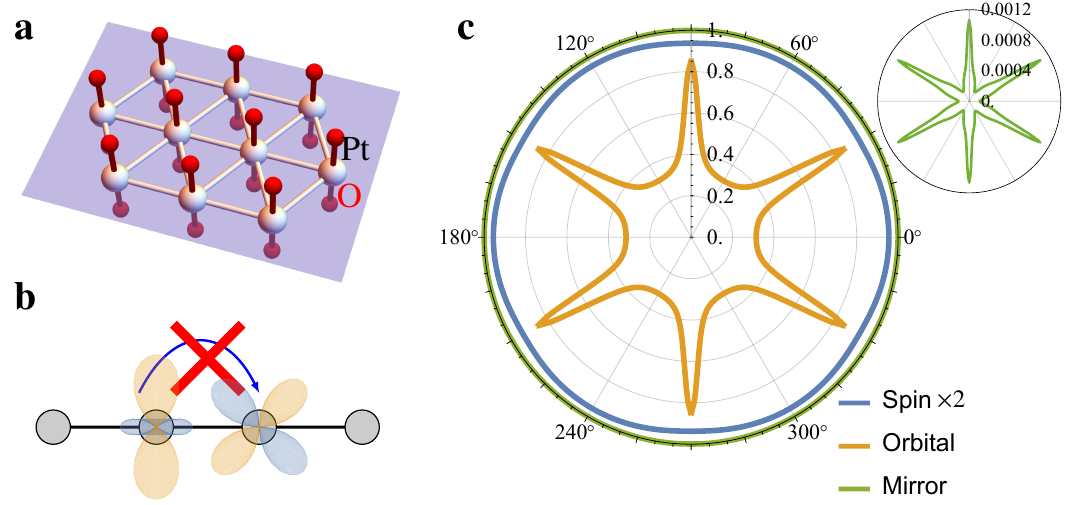}
\caption{
Approximate basal mirror symmetry of PtCoO$_2$. (a) Pt layer with the adjacent O atoms.
(b) Schematic hopping process forbidden in the basal-mirror-symmetric limit.
(c) Mirror, spin, and orbital polarizations on the Fermi surface. The inset shows the deviation of the mirror polarization from its saturation value, $1-|\langle\sigma_h\rangle|$.
}
\label{fig:polarization}
\end{figure}

The key is the approximate basal mirror symmetry $\sigma_h:z\rightarrow-z$.  This symmetry is absent in the full delafossite structure because of the ABC stacking, but is respected by a single Pt layer and its adjacent oxygen layers [Fig.~\ref{fig:polarization}(a)], which primarily determine the electronic structure near the Fermi level.  
Although the present model is defined on a two-dimensional lattice, the atomic orbitals retain their three-dimensional spatial character, which can be classified as even or odd under $\sigma_h$.  The basal mirror symmetry therefore strongly constrains their hybridization; for example, hopping between the odd $d_{xz}$ orbital and the even $d_{3z^2-r^2}$ orbital is forbidden in the mirror-symmetric limit [Fig.~\ref{fig:polarization}(b)].

Consequently, the Fermi-surface states remain very close to eigenstates of the basal mirror operation.  To quantify this, we define the mirror polarization for the Kramers-degenerate band as $|\langle\theta,+|\sigma_h|\theta,+\rangle|$, where $|\theta,+\rangle$ and $|\theta,-\rangle$ are two orthonormal states on the Fermi surface parametrized by the angle $\theta$, chosen to satisfy $\langle\theta,+|\sigma_h|\theta,-\rangle=0$.  Figure~\ref{fig:polarization}(c) shows the mirror polarization (green curve) as a function of $\theta$.  The green curve remains close to unity over the entire Fermi surface, with a deviation of approximately $10^{-3}$ or less (see inset).

This approximate conservation implies a separation of relaxation time scales under mirror-preserving scattering.  The momentum distribution first relaxes within each mirror sector, whereas transitions between the two sectors, and hence the relaxation of the mirror polarization, occur much more slowly.  
The latter process can be described in analogy with the Elliott--Yafet mechanism.
For a scattering potential $W$ that preserves the basal mirror symmetry, $[W,\sigma_h]=0$, the mirror-flip rate is given by
\begin{equation}
\Gamma_{+\rightarrow-}(\theta)=\frac{2\pi}{\hbar}\sum_{\theta'}
|\langle\theta',-|W|\theta,+\rangle|^2
\delta(\varepsilon_{\theta',-}-\varepsilon_{\theta,+}).
\label{eq:mirror-flip}
\end{equation}
In the exact mirror-symmetric limit, $|\theta,+\rangle$ and $|\theta,-\rangle$ have mirror eigenvalues $+i$ and $-i$, respectively, and the matrix element in Eq.~(\ref{eq:mirror-flip}) vanishes.  In the actual system, weak interlayer coupling breaks the basal mirror symmetry and produces a small admixture of the opposite mirror sector, resulting in a finite matrix element.  To quantify this admixture, we decompose a state that belongs predominantly to the $+i$ sector as
\begin{equation}
|\theta,+\rangle
=\sqrt{1-b_\theta^2}\,|\mu_+(\theta)\rangle
+b_\theta e^{i\phi_\theta}|\mu_-(\theta)\rangle,
\end{equation}
where $\sigma_h|\mu_\pm(\theta)\rangle=\pm i|\mu_\pm(\theta)\rangle$.  Thus, $b_\theta^2$ is the weight of the component with the opposite mirror eigenvalue.  The mirror expectation value of this state satisfies $|\langle\theta,+|\sigma_h|\theta,+\rangle|=1-2b_\theta^2$, which gives
\begin{equation}
b_\theta^2=\frac{1-|\langle\theta,+|\sigma_h|\theta,+\rangle|}{2},
\end{equation}
in direct analogy with the spin-mixing parameter in the Elliott--Yafet mechanism.  For mirror-preserving scattering, the matrix element between states belonging predominantly to opposite mirror sectors is linear in these small admixtures, so the corresponding transition probability is of order $b^2$.  An Elliott-type estimate therefore gives $1/\tau_{\mathcal M}\sim b^2/\tau_p$, where $b^2$ denotes a representative Fermi-surface average of $b_\theta^2$.  Since $b_\theta^2$ is of order $10^{-3}$ or less, this estimate suggests that the long momentum-relaxation time of PtCoO$_2$ can lead to a long lifetime of the mirror polarization.  Note that this suppression applies only to mirror-preserving scattering.  Mirror-breaking perturbations, such as oxygen vacancies and surface or interface disorder, can directly couple the two mirror sectors and are not subject to this selection rule.

The mirror-polarized states on the Fermi surface also carry substantial spin and orbital polarizations, $\langle \theta,+|S_z|\theta,+\rangle$ and $\langle \theta,+|L_z|\theta,+\rangle$, as shown in Fig.~\ref{fig:polarization}(c).  Relaxation within a given mirror sector therefore does not eliminate these angular-momentum polarizations.  Their complete relaxation requires the much slower transitions between the two mirror sectors.  The spin and orbital relaxation times in PtCoO$_2$ may consequently be anomalously long despite the strong SOC.

\section{Discussion}

In this work, we have shown that PtCoO$_2$ is an intrinsically multiorbital metal despite its single and apparently simple Fermi surface.  In the absence of SOC, the electronic structure contains six type-II Dirac crossings protected by the vertical mirror symmetries immediately below the Fermi energy.  The strong SOC of Pt gaps these crossings and generates large spin and orbital Berry curvatures in their vicinity.  The resulting intrinsic spin Hall conductivity is comparable in magnitude to the experimentally measured value in fcc Pt.  The momentum-resolved orbital Berry curvature has a dipolar structure around the gapped crossings, while the total intrinsic orbital Hall conductivity is small at the stoichiometric chemical potential.
We have further shown that the Fermi-surface states are nearly eigenstates of an approximate basal mirror operation and carry correlated mirror, spin, and orbital polarizations.  For mirror-preserving scattering, the approximate conservation of the mirror polarization suppresses transitions between the two mirror sectors.  This mechanism may result in long spin and orbital polarization lifetimes despite the strong SOC.

Beyond the constraints it imposes on relaxation, the approximate basal mirror symmetry also provides a useful reference point for organizing the low-energy band structure.  As detailed in the Appendix, imposing this symmetry on the two-dimensional Pt model yields nonzero band-resolved mirror Chern numbers, analogous to the spin Chern number of the Kane--Mele model with conserved $S_z$ \cite{PhysRevLett.95.226801}, and characteristic boundary-state connectivity, while restoring the weak mirror-breaking terms opens small avoided gaps in the boundary spectrum.  Although PtCoO$_2$ is metallic, this analysis illustrates how low-energy electronic states can retain signatures of a symmetry that is absent from the full crystal.  In insulating systems, an analogous separation between exact crystal symmetry and emergent low-energy symmetry could have more direct consequences for transport, potentially producing nearly quantized responses inherited from a higher-symmetry parent phase.

Taken together, our results show that the generation and relaxation of angular momentum need not be governed by the same microscopic ingredients.  In PtCoO$_2$, strong SOC and avoided multiorbital crossings generate intrinsic transverse responses, whereas the approximate basal mirror symmetry suppresses scattering processes that relax the associated polarizations.  This separation suggests a materials-design principle in which Berry-curvature hot spots are combined with an approximately conserved crystalline quantum number, potentially enabling both efficient angular-momentum generation and long-distance transport.  A direct test of this mechanism would be to compare the polarization relaxation caused by mirror-preserving and mirror-breaking disorder.

\appendix

\section{Topological characterization of the approximate mirror symmetry}
\label{app:mirror-topology}
\label{app:band-topology}

In this Appendix, we present complementary topological characterizations of the electronic structure discussed in the main text.  We first analyze the same two-dimensional nine-orbital Pt model used for the transport calculations, comparing its classification under the exact crystal symmetries with that of an idealized mirror-symmetric parent model.  We then discuss how the classification changes when the Co and O degrees of freedom and the three-dimensional band structure are included.  Finally, we describe the metastable Wilson-loop topology of isolated Kramers pairs.  These three viewpoints concern different choices of symmetry and band subspace, but together clarify which topological features are exact and which survive only as consequences of the approximate basal mirror symmetry.

We begin with the two-dimensional Pt tight-binding Hamiltonian $H_{\mathrm{tot}}$.  Because $\sigma_h$ is not an exact symmetry of the delafossite crystal, a mirror Chern number is not strictly defined for $H_{\mathrm{tot}}$.  The mirror-breaking terms are, however, very small near the Fermi level.  We therefore compare the full Hamiltonian with an exactly mirror-symmetric parent Hamiltonian obtained from the decomposition
\begin{equation}
H_{\mathrm{tot}}=H_{\mathcal M}+H_{\overline{\mathcal M}},
\end{equation}
where
\begin{equation}
H_{\mathcal M}=\frac{1}{2}\left(H_{\mathrm{tot}}+\sigma_h H_{\mathrm{tot}}\sigma_h^{-1}\right)
\end{equation}
is exactly mirror symmetric and $H_{\overline{\mathcal M}}=H_{\mathrm{tot}}-H_{\mathcal M}$ contains the mirror-breaking terms.

\begin{figure}
\centering
\includegraphics[width=\linewidth]{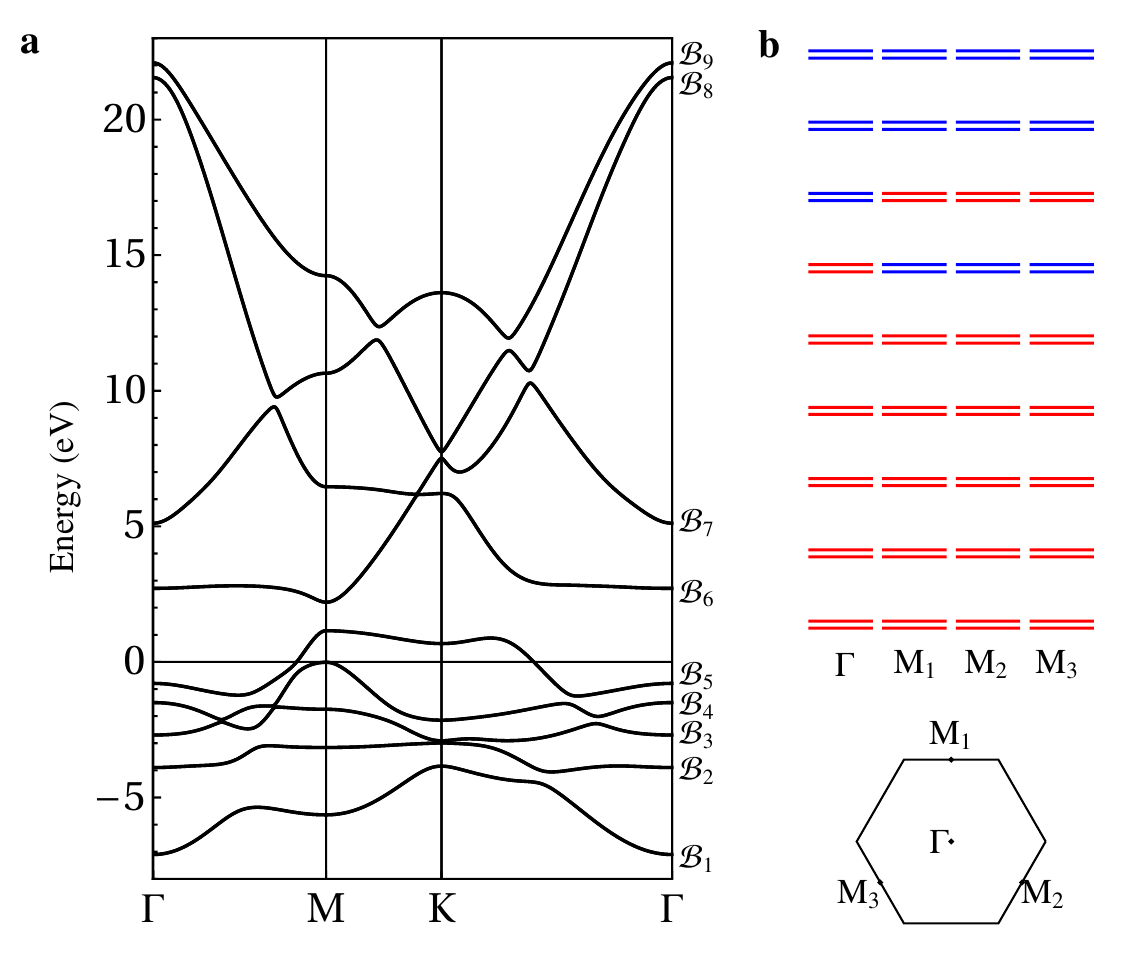}
\caption{
(a) Band structure of the nine-band tight-binding model with SOC along high-symmetry lines.
(b) Inversion eigenvalues at the time-reversal-invariant momenta $\Gamma$, M$_1$, M$_2$, and M$_3$; red and blue denote eigenvalues $+1$ and $-1$, respectively.
}
\label{fig:suppl:bs}
\end{figure}

\begin{figure*}
\centering
\includegraphics[width=\textwidth]{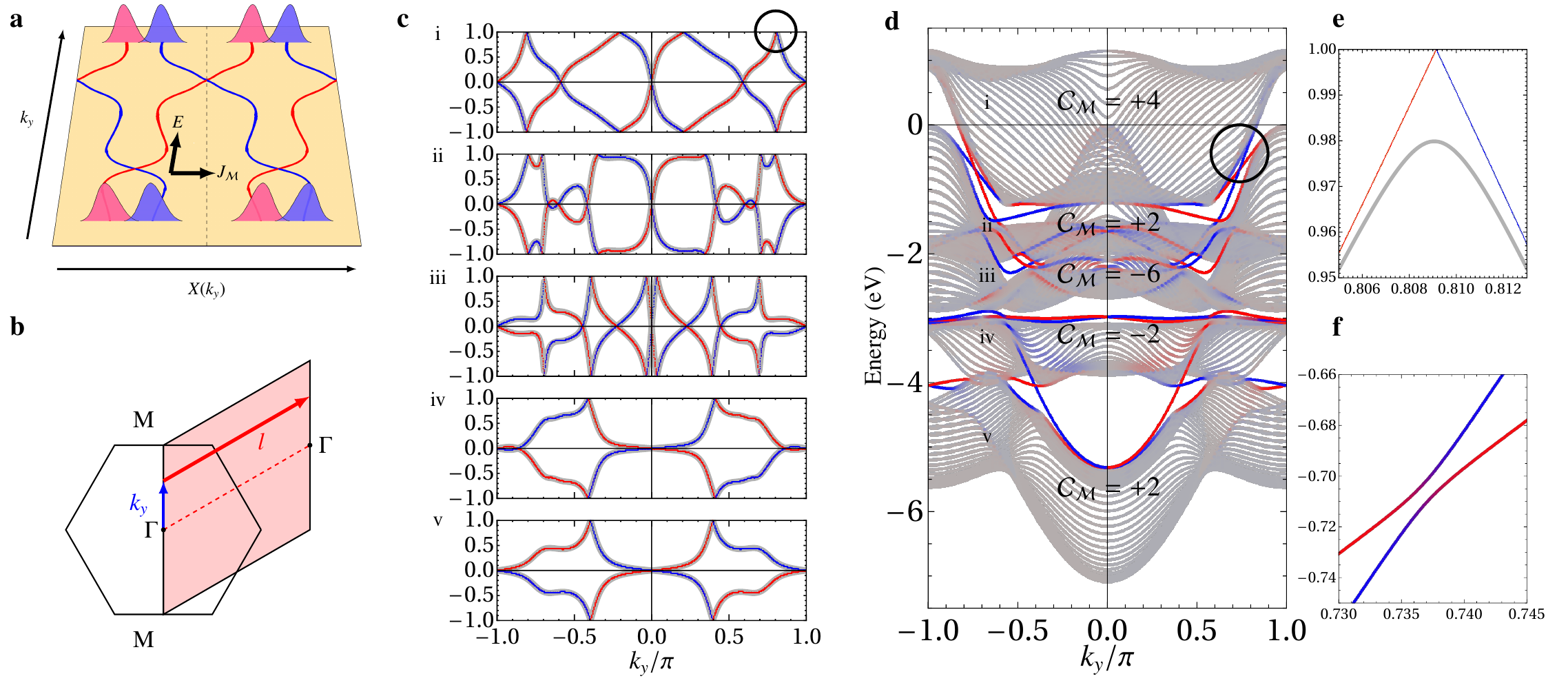}
\caption{
Topological structure of the approximate mirror-symmetric model.
(a) Schematic motion of the Wannier centers and the associated mirror Hall current.
(b) Momentum-space path used for the Wilson loop.
(c) Wilson-loop eigenvalue flow for the mirror-symmetrized model and the full model.
(d) Slab spectrum, with the color scale indicating the mirror expectation value of the edge states.
(e),(f) Enlargements of the regions indicated in (c) and (d), respectively.
}
\label{fig:topo}
\end{figure*}

\begin{figure}
\centering
\includegraphics[width=.6\linewidth]{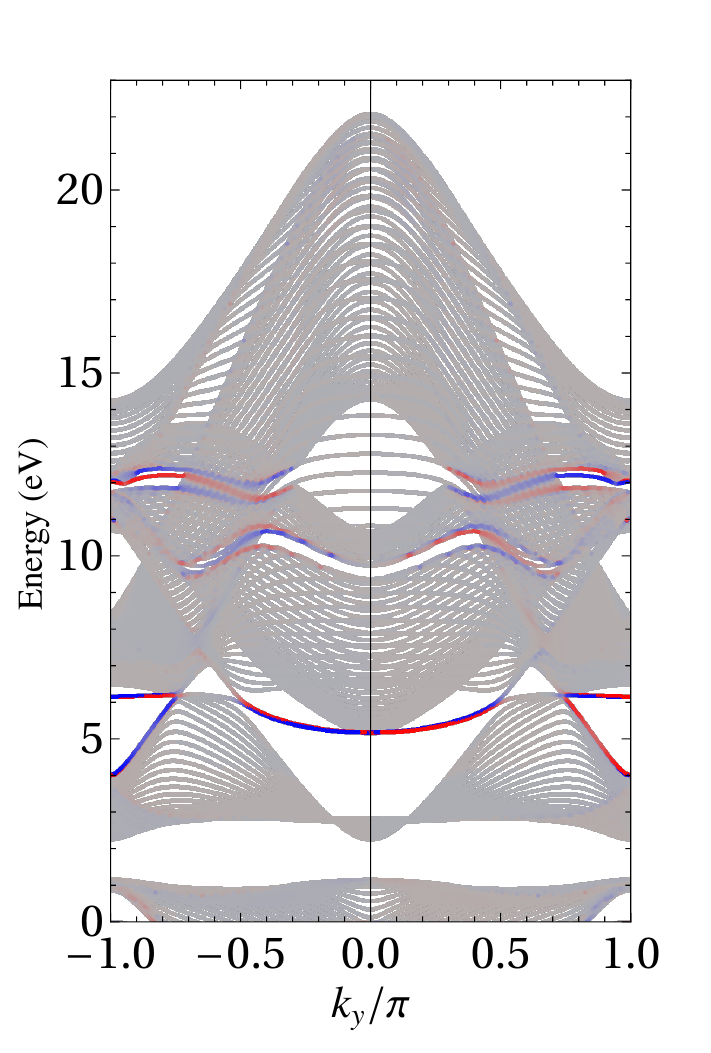}
\caption{
Band structure with edge states above the Fermi level.
}
\label{fig:suppl:bs-2}
\end{figure}

PtCoO$_2$ belongs to space group $R\bar{3}m$ (No.~166), with point group $D_{3d}$.  The combination of time-reversal symmetry $\mathcal T$ and inversion $I$ makes every band of the two-dimensional model Kramers degenerate throughout the Brillouin zone.  We label the nine Kramers pairs of the Pt-only model, in ascending energy, by $\mathcal B_1,\ldots,\mathcal B_9$ [Fig.~\ref{fig:suppl:bs}(a)].  Any two successive bands are separated by a direct gap at every momentum, although their energy ranges may overlap.  We denote the direct gap between $\mathcal B_i$ and $\mathcal B_{i+1}$ by $\Delta_{i,i+1}$.  The Fermi level intersects $\mathcal B_5$.

We first characterize the bands using only the exact symmetries of $H_{\mathrm{tot}}$.  The inversion eigenvalues at the four time-reversal-invariant momenta determine the Fu--Kane--Mele $\mathbb Z_2$ index of each Kramers pair \cite{FuKane_inversion}.  Only $\mathcal B_6$ and $\mathcal B_7$ have a nontrivial $\mathbb Z_2$ index [Fig.~\ref{fig:suppl:bs}(b)].  The helical edge states in $\Delta_{67}$ are therefore protected by time-reversal symmetry alone.  The other edge states visible in Figs.~\ref{fig:topo}(d) and \ref{fig:suppl:bs-2} are not explained by these $\mathbb Z_2$ indices and instead reflect the nearby mirror-symmetric limit.

We next characterize the mirror-symmetric parent Hamiltonian $H_{\mathcal M}$.  Its topology can be diagnosed from hybrid Wannier functions, which are localized in one direction and retain Bloch character in the other.  Their centers are obtained from the non-Abelian Wilson loop \cite{PhysRevB.84.075119,PhysRevB.83.035108}
\begin{gather}
\mathcal{W}[l]=\mathcal{P}\exp\left[-i\int_l d\bm{k}\cdot\bm{\mathcal A}(\bm{k})\right],
\label{eq:WL}\\
\mathcal{A}^{mn}_{\mu}(\bm{k})=-i\langle \bm{k}m|\partial_{k^\mu}|\bm{k}n\rangle,
\end{gather}
where $l$ winds once around the Brillouin zone as shown in Fig.~\ref{fig:topo}(b).  For an isolated Kramers pair, the Wilson-loop eigenvalues may be written as $e^{\pm 2\pi iX(k_y)/a}$, with $\pm X(k_y)$ the two hybrid-Wannier centers.  A winding of these centers across unit cells represents a transverse, charge-neutral flow of the two members of the Kramers pair [Fig.~\ref{fig:topo}(a)].

\begin{figure*}[t]
\centering
\includegraphics[width=.9\textwidth]{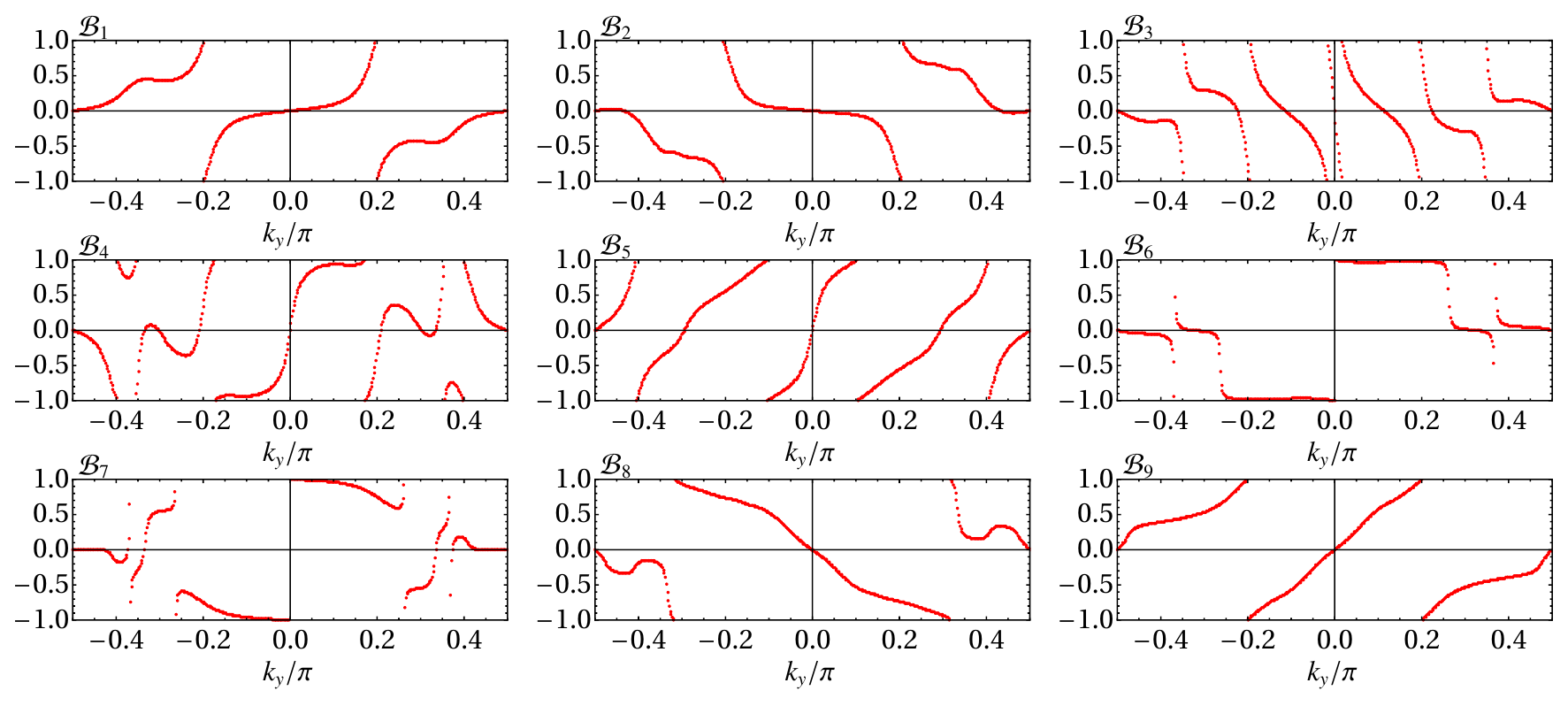}
\caption{
Wilson-loop eigenvalue flow $X(k_y)$, in units of $a/2$, in the $\sigma_h=+i$ sector for the successive bands of the mirror-symmetric Hamiltonian $H_{\mathcal{M}}$.
}
\label{fig:suppl:wl}
\end{figure*}

Because $H_{\mathcal M}$ commutes with $\sigma_h$, each Kramers pair separates into the mirror sectors
\begin{equation}
M_\pm=\{|\mu_\pm\rangle:\sigma_h|\mu_\pm\rangle=\pm i|\mu_\pm\rangle\}.
\end{equation}
Each sector has a Chern number $\mathcal C(M_\pm)$.  Time-reversal symmetry requires $\mathcal C(M_+)=-\mathcal C(M_-)$, while their difference defines the mirror Chern number
\begin{equation}
\mathcal C_{\mathcal M}=\frac{\mathcal C(M_+)-\mathcal C(M_-)}{2}.
\end{equation}
Equivalently, imposing $\sigma_h$ enlarges the effective point group to $D_{6h}=D_{3d}\times\{E,\sigma_h\}$ and permits a Chern-number calculation in either mirror sector \cite{Teo_mirror_Z2}.  For the $\sigma_h=+i$ sector we obtain
\begin{equation}
\{C_1^+(\mathcal B_i)\}_{i=1}^{9}={}\{+2,-2,-6,+2,+4,
-3,+3,-2,+2\},
\label{eq:band-mirror-chern}
\end{equation}
with $C_1^-(\mathcal B_i)=-C_1^+(\mathcal B_i)$ by time reversal.  These integers agree with the $\mathbb Z$ classification of two-dimensional mirror-symmetric systems in class AII \cite{Sato_1}.  Figure~\ref{fig:topo}(c) shows the Wilson-loop flows of the five bands up to the Fermi-surface band, ordered downward in energy, while Fig.~\ref{fig:suppl:wl} shows the corresponding flows for all nine bands in the $\sigma_h=+i$ sector.

Bulk--boundary correspondence applied separately to a mirror sector predicts two, zero, six, four, zero, three, zero, and two chiral branches in the successive gaps $\Delta_{12}$ through $\Delta_{89}$, respectively \cite{GrafPorta_BBC}.  Accordingly, the slab calculation exhibits edge states in $\Delta_{12}$, $\Delta_{34}$, $\Delta_{45}$, $\Delta_{67}$, and $\Delta_{89}$, but not in $\Delta_{23}$, $\Delta_{56}$, or $\Delta_{78}$ [Figs.~\ref{fig:topo}(d) and \ref{fig:suppl:bs-2}].  In particular,
\begin{equation}
\sum_{i=1}^{5}C_1^+(\mathcal B_i)=+2-2-6+2+4=0,
\end{equation}
consistent with the absence of edge states in $\Delta_{56}$.  By contrast, the cumulative indices below and above $\Delta_{45}$ are $-4$ and $+4$, respectively, accounting for the mirror-polarized branches crossing the Fermi level.

Finally, we restore the mirror-breaking term $H_{\overline{\mathcal M}}$.  The Wilson-loop trajectories of $H_{\mathrm{tot}}$ remain close to those of $H_{\mathcal M}$ but acquire avoided crossings away from the time-reversal-invariant values $k_y=0$ and $\pi$ [Figs.~\ref{fig:topo}(c) and \ref{fig:topo}(e)].  The mirror-polarized edge states likewise remain clearly visible, although small gaps open where exact mirror symmetry would protect their crossings [Figs.~\ref{fig:topo}(d) and \ref{fig:topo}(f)].  The mirror Chern numbers are therefore not exact invariants of $H_{\mathrm{tot}}$, but they accurately organize its boundary spectrum in the nearly mirror-symmetric regime.

\subsection{Three-dimensional classification}
\label{app:3D}

\begin{figure}[t]
\centering
\includegraphics[width=\linewidth]{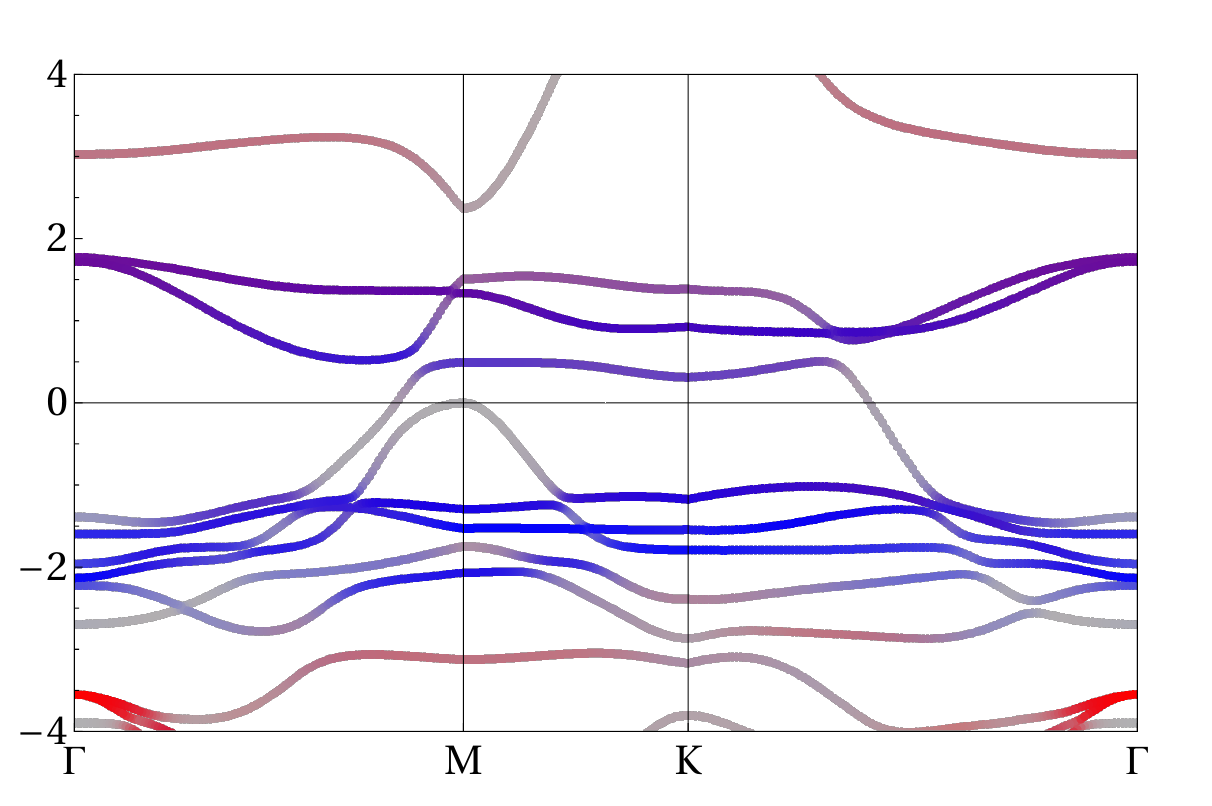}
\caption{
Band structure of the twenty-band tight-binding model with SOC along high-symmetry lines of the two-dimensional Brillouin zone. The Co and O weights are represented by blue and red, respectively.
}
\label{fig:suppl:3d}
\end{figure}

The two-dimensional Pt-only model is designed to capture the in-plane electronic structure and transport.  In the crystal, however, Pt-derived bands weakly hybridize with bands of the CoO$_2$ layers, and their intersections can change the topological classification.  To examine this effect, we also constructed a twenty-band three-dimensional tight-binding model containing Pt orbitals together with the Co $3d$ and O $2p$ orbitals at the two inequivalent oxygen positions.

Figure~\ref{fig:suppl:3d} shows the resulting band structure, with the Co and O contributions indicated by blue and red, respectively.  The Co $3d$ states split into lower $a_{1g}$ and $e_g^\pi$ states and upper $e_g^\sigma$ states under the crystal field, producing an insulating CoO$_2$ sector.  The magnitude of this splitting may be underestimated by semilocal density-functional theory because of correlations in the Co $3d$ shell \cite{Kushwaha2015}.  The Pt Fermi-surface band intersects the Co $e_g^\sigma$ bands and undergoes a band inversion at M, interchanging their inversion eigenvalues.  In the three-dimensional classification this gives the Fermi-surface band a nontrivial strong index and produces helical boundary states between the Pt-derived band and the Co $e_g^\sigma$ bands.  This classification differs from that of the isolated two-dimensional Pt model, illustrating that the invariant assigned to a selected set of bands depends on whether the weakly coupled CoO$_2$ degrees of freedom are retained.

\subsection{Metastable Wilson-loop topology}
\label{app:fragile}

The Wilson-loop spectrum also connects the approximate mirror-symmetric model to metastable, or fragile, band topology.  In hexagonal systems, crystalline symmetries and time reversal can protect nontrivial Wilson-loop windings of isolated groups of bands \cite{BouhonSlager_1,Bradlyn_WilC3,1808.05375}.  Such topology may also be discussed through the splitting of elementary band representations by energy gaps \cite{TQC,Cano_BEBRs}.  In PtCoO$_2$, Pt and Co occupy the Wyckoff positions $3a$ and $3b$, respectively, while O occupies $6c$; none of these positions induces a separable elementary band representation in space group 166 \cite{Elcoro:ks5574}.  We therefore focus on the Wilson-loop characterization.

In the mirror-symmetric parent model, inversion and the basal mirror imply $C_{2z}=I\sigma_h$.  The combined antiunitary symmetry $C_{2z}\mathcal T$, with $(C_{2z}\mathcal T)^2=+1$, constrains the Wilson loop of an isolated Kramers pair to $\mathrm{SO}(2)$.  Its winding is therefore classified by
\begin{equation}
\pi_1[\mathrm{SO}(2)]=\mathbb Z.
\end{equation}
Consequently, if $\sigma_h$ and $I$ are broken while $C_{2z}$ is retained, the Wilson-loop crossings at phases $0$ and $\pi$ remain protected by $C_{2z}\mathcal T$.  The integer winding is meaningful for an isolated Kramers pair separated by direct gaps from the other bands.  Upon combining several pairs, however, the relevant homotopy group becomes $\pi_1[\mathrm{SO}(n>2)]=\mathbb Z_2$, so the integer characterization is not a stable invariant under the addition and hybridization of further bands.  The Wilson-loop windings in PtCoO$_2$ may therefore be viewed as a metastable band property rather than a robust thermodynamic topology.

Different crystalline perturbations can, in principle, separate the mirror-Chern and metastable aspects of this parent model.  For example, at a Pt-terminated surface the missing oxygen environment on one side strongly breaks $\sigma_h$, whereas the breaking of $C_{2z}$ can remain weak if it is controlled primarily by coupling to the more distant Co layer.  Surface-sensitive probes could therefore access Wilson-loop-derived boundary features even after mirror protection is lost.  This possibility is distinct from the bulk transport mechanism considered in the main text.

As a broader perspective emerging from the analysis above, PtCoO$_2$ exemplifies a situation in which the relevant low-dimensional degrees of freedom reside in weakly coupled Pt layers and possess an effective symmetry absent from the full crystal.  The distinction between such an effective symmetry and the exact crystal symmetry may have more direct consequences in insulators than in the present metallic system.  When the local electronic environment has a higher symmetry than the full crystal, the decoupled subsystems may individually realize a well-defined symmetry-protected topological phase.  Weak coupling between them would then remove the exact protection and open small avoided gaps in the boundary spectrum without necessarily closing the bulk insulating gap.  Such a material would not be topological under the strict symmetry classification of the full crystal, but over energy, temperature, or length scales larger than the weak symmetry-breaking scale it could retain clear signatures of the higher-symmetry parent phase.  Low-dimensional compounds and artificial superstructures may therefore provide settings in which this distinction between exact and emergent symmetry can be investigated more directly. We note that similar conclusions have been reached in other papers, e.g., Refs.~\cite{Guo2022,Zhang2025}.

\bibliography{reference}

@article{Ji2026,
  title = {{Polar nano-regions enable large spin Hall conductivity in metallic PtCoO$_2$}},
  volume = {25},
  ISSN = {1476-4660},
  url = {http://dx.doi.org/10.1038/s41563-026-02640-4},
  DOI = {10.1038/s41563-026-02640-4},
  number = {10},
  journal = {Nat. Mater.},
  publisher = {Springer Science and Business Media LLC},
  author = {Ji,  Guiping and Zheng,  Yi and Zhang,  Yuejie and Liang,  Yuhan and Wei,  Renhuai and Zhou,  Hang and Jiang,  Yuanyuan and Zhang,  Yang and Lin,  Hao and Bai,  Hao and Song,  Qi and Li,  Xiaojiang and Hazra,  Sankalpa and Chen,  Aitian and Xiao,  Cancheng and Jiang,  Dingsong and Li,  Chao and Huang,  Zewei and Du,  Yifeng and Skowroński,  Witold and Guo,  Jinming and Li,  Peng and Zhang,  Xixiang and Tang,  Jianshi and Gopalan,  Venkatraman and Schlom,  Darrell G. and Yang,  Luyi and Jiang,  Wanjun and Zhu,  Xuebin and Lin,  Yuan-Hua and Yi,  Di and Yu,  Pu and Shao,  Dingfu and Ralph,  Daniel C. and Yu,  Rong and Nan,  Tianxiang},
  year = {2026},
  month = June,
  pages = {1769}
}

@article{Sunko2020,
  title = {Probing spin correlations using angle-resolved photoemission in a coupled metallic/Mott insulator system},
  volume = {6},
  ISSN = {2375-2548},
  url = {http://dx.doi.org/10.1126/sciadv.aaz0611},
  DOI = {10.1126/sciadv.aaz0611},
  number = {6},
  journal = {Sci. Adv.},
  publisher = {American Association for the Advancement of Science (AAAS)},
  author = {Sunko,  V. and Mazzola,  F. and Kitamura,  S. and Khim,  S. and Kushwaha,  P. and Clark,  O. J. and Watson,  M. D. and Marković,  I. and Biswas,  D. and Pourovskii,  L. and Kim,  T. K. and Lee,  T.-L. and Thakur,  P. K. and Rosner,  H. and Georges,  A. and Moessner,  R. and Oka,  T. and Mackenzie,  A. P. and King,  P. D. C.},
  year = {2020},
  pages = {eaaz0611},
  month = Feb 
}

@article{Putzke2020,
  title = {{$h/e$ oscillations in interlayer transport of delafossites}},
  volume = {368},
  ISSN = {1095-9203},
  url = {http://dx.doi.org/10.1126/science.aay8413},
  DOI = {10.1126/science.aay8413},
  number = {6496},
  journal = {Science},
  publisher = {American Association for the Advancement of Science (AAAS)},
  author = {Putzke,  Carsten and Bachmann,  Maja D. and McGuinness,  Philippa and Zhakina,  Elina and Sunko,  Veronika and Konczykowski,  Marcin and Oka,  Takashi and Moessner,  Roderich and Stern,  Ady and K\"{o}nig,  Markus and Khim,  Seunghyun and Mackenzie,  Andrew P. and Moll,  Philip J.W.},
  year = {2020},
  month = June,
  pages = {1234}
}

@article{Arnold2020,
  title = {{Fermi surface of {PtCoO}$_2$ from quantum oscillations and electronic structure calculations}},
  author = {Arnold, F. and Naumann, M. and Rosner, H. and Kikugawa, N. and Graf, D. and Balicas, L. and Terashima, T. and Uji, S. and Takatsu, H. and Khim, S. and Mackenzie, A. P. and Hassinger, E.},
  journal = {Phys. Rev. B},
  volume = {101},
  issue = {19},
  pages = {195101},
  numpages = {9},
  year = {2020},
  month = {May},
  publisher = {American Physical Society},
  doi = {10.1103/PhysRevB.101.195101},
  url = {https://link.aps.org/doi/10.1103/PhysRevB.101.195101}
}

@article{Sunko2020b,
  title = {Controlled Introduction of Defects to Delafossite Metals by Electron Irradiation},
  author = {Sunko, V. and McGuinness, P. H. and Chang, C. S. and Zhakina, E. and Khim, S. and Dreyer, C. E. and Konczykowski, M. and Borrmann, H. and Moll, P. J. W. and K\"onig, M. and Muller, D. A. and Mackenzie, A. P.},
  journal = {Phys. Rev. X},
  volume = {10},
  issue = {2},
  pages = {021018},
  numpages = {16},
  year = {2020},
  month = {Apr},
  publisher = {American Physical Society},
  doi = {10.1103/PhysRevX.10.021018},
  url = {https://link.aps.org/doi/10.1103/PhysRevX.10.021018}
}

@article{McGuinness2021,
  title = {Low-symmetry nonlocal transport in microstructured squares of delafossite metals},
  volume = {118},
  ISSN = {1091-6490},
  url = {http://dx.doi.org/10.1073/pnas.2113185118},
  DOI = {10.1073/pnas.2113185118},
  number = {47},
  journal = {Proc. Natl. Acad. Sci. U.S.A.},
  publisher = {National Academy of Sciences},
  author = {McGuinness,  Philippa H. and Zhakina,  Elina and K\"{o}nig,  Markus and Bachmann,  Maja D. and Putzke,  Carsten and Moll,  Philip J. W. and Khim,  Seunghyun and Mackenzie,  Andrew P.},
  year = {2021},
  pages = {e2113185118},
  month = Nov 
}

@article{Bachmann2022,
  title = {{Directional ballistic transport in the two-dimensional metal {PdCoO}$_2$}},
  volume = {18},
  ISSN = {1745-2481},
  url = {http://dx.doi.org/10.1038/s41567-022-01570-7},
  DOI = {10.1038/s41567-022-01570-7},
  number = {7},
  journal = {Nat. Phys.},
  publisher = {Springer Science and Business Media LLC},
  author = {Bachmann,  Maja D. and Sharpe,  Aaron L. and Baker,  Graham and Barnard,  Arthur W. and Putzke,  Carsten and Scaffidi,  Thomas and Nandi,  Nabhanila and McGuinness,  Philippa H. and Zhakina,  Elina and Moravec,  Michal and Khim,  Seunghyun and K\"{o}nig,  Markus and Goldhaber-Gordon,  David and Bonn,  Douglas A. and Mackenzie,  Andrew P. and Moll,  Philip J. W.},
  year = {2022},
  month = May,
  pages = {819}
}

@article{Zhakina2023,
  title = {Crossing the ballistic-ohmic transition via high energy electron irradiation},
  author = {Zhakina, Elina and McGuinness, Philippa H. and K\"onig, Markus and Grasset, Romain and Bachmann, Maja D. and Khim, Seunghyun and Putzke, Carsten and Moll, Philip J. W. and Konczykowski, Marcin and Mackenzie, Andrew P.},
  journal = {Phys. Rev. B},
  volume = {107},
  issue = {9},
  pages = {094203},
  numpages = {8},
  year = {2023},
  month = {Mar},
  publisher = {American Physical Society},
  doi = {10.1103/PhysRevB.107.094203},
  url = {https://link.aps.org/doi/10.1103/PhysRevB.107.094203}
}

@article{Zhang2024,
  title = {Crystal-chemical origins of the ultrahigh conductivity of metallic delafossites},
  volume = {15},
  ISSN = {2041-1723},
  url = {http://dx.doi.org/10.1038/s41467-024-45239-6},
  DOI = {10.1038/s41467-024-45239-6},
  number = {1},
  journal = {Nat. Commun.},
  publisher = {Springer Science and Business Media LLC},
  author = {Zhang,  Yi and Tutt,  Fred and Evans,  Guy N. and Sharma,  Prachi and Haugstad,  Greg and Kaiser,  Ben and Ramberger,  Justin and Bayliff,  Samuel and Tao,  Yu and Manno,  Mike and Garcia-Barriocanal,  Javier and Chaturvedi,  Vipul and Fernandes,  Rafael M. and Birol,  Turan and Seyfried,  William E. and Leighton,  Chris},
  year = {2024},
  pages = {1399},
  month = Feb 
}

@article{Baker2024,
  title = {{Nonlocal Electrodynamics in Ultrapure {PdCoO}$_2$}},
  author = {Baker, Graham and Branch, Timothy W. and Bobowski, J. S. and Day, James and Valentinis, Davide and Oudah, Mohamed and McGuinness, Philippa and Khim, Seunghyun and Sur\'owka, Piotr and Maeno, Yoshiteru and Scaffidi, Thomas and Moessner, Roderich and Schmalian, J\"org and Mackenzie, Andrew P. and Bonn, D. A.},
  journal = {Phys. Rev. X},
  volume = {14},
  issue = {1},
  pages = {011018},
  numpages = {16},
  year = {2024},
  month = {Feb},
  publisher = {American Physical Society},
  doi = {10.1103/PhysRevX.14.011018},
  url = {https://link.aps.org/doi/10.1103/PhysRevX.14.011018}
}

@article{Moravec2026,
  title = {{Directional ballistic magnetotransport in the delafossite metals {PdCoO}$_2$ and {PtCoO}$_2$}},
  volume = {11},
  ISSN = {2397-4648},
  url = {http://dx.doi.org/10.1038/s41535-026-00872-w},
  DOI = {10.1038/s41535-026-00872-w},
  number = {1},
  journal = {npj Quantum Mater.},
  publisher = {Springer Science and Business Media LLC},
  author = {Moravec,  Michal and Baker,  Graham and Bachmann,  Maja D. and Sharpe,  Aaron and Nandi,  Nabhanila and Barnard,  Arthur W. and Putzke,  Carsten and Khim,  Seunghyun and K\"{o}nig,  Markus and Goldhaber-Gordon,  David and Moll,  Philip J. W. and Mackenzie,  Andrew P.},
  year = {2026},
  pages = {44},
  month = May 
}

@article{Sunko:td,
  doi = {10.1038/nature23898},
  url = {https://doi.org/10.1038/nature23898},
  year  = {2017},
  month = {sep},
  publisher = {Springer Nature},
  volume = {549},
  number = {7673},
  pages = {492--496},
  author = {Veronika Sunko and H. Rosner and P. Kushwaha and S. Khim and F. Mazzola and L. Bawden and O. J. Clark and J. M. Riley and D. Kasinathan and M. W. Haverkort and T. K. Kim and M. Hoesch and J. Fujii and I. Vobornik and A. P. Mackenzie and P. D. C. King},
  title = {{Maximal Rashba-like spin splitting via kinetic-energy-coupled inversion-symmetry breaking}},
  journal = {Nature}
}

@article{Daou2017,
  doi = {10.1080/14686996.2017.1393633},
  url = {https://doi.org/10.1080/14686996.2017.1393633},
  year  = {2017},
  month = {nov},
  publisher = {Informa {UK} Limited},
  volume = {18},
  number = {1},
  pages = {919--938},
  author = {Ramzy Daou and Raymond Fr{\'{e}}sard and Volker Eyert and Sylvie H{\'{e}}bert and Antoine Maignan},
  title = {{Unconventional aspects of electronic transport in delafossite oxides}},
  journal = {Sci. Technol. Adv. Mater.}
}

@book{Wien2k,
  title={{Wien2k: An Augmented Plane Wave + Local Orbitals Program for Calculating Crystal Properties}},
  author={Blaha, Peter and Schwarz, Karlheinz and Madsen, GKH and Kvasnicka, Dieter and Luitz, Joachim},
  year={2001},
  publisher={Vienna University of Technology, Wien}
}

@article{w2w,
  doi = {10.1016/j.cpc.2010.08.005},
  url = {https://doi.org/10.1016/j.cpc.2010.08.005},
  year  = {2010},
  month = {nov},
  publisher = {Elsevier {BV}},
  volume = {181},
  number = {11},
  pages = {1888--1895},
  author = {Jan Kune{\v{s}} and Ryotaro Arita and Philipp Wissgott and Alessandro Toschi and Hiroaki Ikeda and Karsten Held},
  title = {{Wien2wannier: From linearized augmented plane waves to maximally localized Wannier functions}},
  journal = {Comput. Phys. Commun.}
}

@article{Wannier,
  title = {{Maximally localized generalized Wannier functions for composite energy bands}},
  author = {Marzari, Nicola and Vanderbilt, David},
  journal = {Phys. Rev. B},
  volume = {56},
  issue = {20},
  pages = {12847--12865},
  numpages = {0},
  year = {1997},
  month = {Nov},
  publisher = {American Physical Society},
  doi = {10.1103/PhysRevB.56.12847},
  url = {https://link.aps.org/doi/10.1103/PhysRevB.56.12847}
}

@article{Wannier-2,
  title = {{Maximally localized Wannier functions for entangled energy bands}},
  author = {Souza, Ivo and Marzari, Nicola and Vanderbilt, David},
  journal = {Phys. Rev. B},
  volume = {65},
  issue = {3},
  pages = {035109},
  numpages = {13},
  year = {2001},
  month = {Dec},
  publisher = {American Physical Society},
  doi = {10.1103/PhysRevB.65.035109},
  url = {https://link.aps.org/doi/10.1103/PhysRevB.65.035109}
}

@article{PBE,
  title = {{Generalized Gradient Approximation Made Simple}},
  author = {Perdew, John P. and Burke, Kieron and Ernzerhof, Matthias},
  journal = {Phys. Rev. Lett.},
  volume = {77},
  issue = {18},
  pages = {3865--3868},
  numpages = {0},
  year = {1996},
  month = {Oct},
  publisher = {American Physical Society},
  doi = {10.1103/PhysRevLett.77.3865},
  url = {https://link.aps.org/doi/10.1103/PhysRevLett.77.3865}
}

@article{Elliott1954,
  title = {{Theory of the Effect of Spin-Orbit Coupling on Magnetic Resonance in Some Semiconductors}},
  author = {Elliott, R. J.},
  journal = {Phys. Rev.},
  volume = {96},
  issue = {2},
  pages = {266--279},
  numpages = {0},
  year = {1954},
  month = {Oct},
  publisher = {American Physical Society},
  doi = {10.1103/PhysRev.96.266},
  url = {https://link.aps.org/doi/10.1103/PhysRev.96.266}
}

@incollection{Yafet1963,
  doi = {10.1016/s0081-1947(08)60259-3},
  url = {https://doi.org/10.1016/s0081-1947(08)60259-3},
  year  = {1963},
  publisher = {Elsevier},
  pages = {1--98},
  author = {Y. Yafet},
  title = {{g Factors and Spin-Lattice Relaxation of Conduction Electrons}},
  booktitle = {Solid State Physics}
}

@article{Dyakonov1972,
  title={{Spin relaxation of conduction electrons in noncentrosymmetric semiconductors}},
  author={Dyakonov, MI and Perel, VI},
  journal={Sov. Phys. Solid State},
  volume={13},
  number={12},
  pages={3023--3026},
  year={1972}
}

@article{Zutic2004,
  title = {{Spintronics: Fundamentals and applications}},
  author = {\ifmmode \check{Z}\else \v{Z}\fi{}uti\ifmmode \acute{c}\else \'{c}\fi{}, Igor and Fabian, Jaroslav and Das Sarma, S.},
  journal = {Rev. Mod. Phys.},
  volume = {76},
  issue = {2},
  pages = {323--410},
  numpages = {0},
  year = {2004},
  month = {Apr},
  publisher = {American Physical Society},
  doi = {10.1103/RevModPhys.76.323},
  url = {https://link.aps.org/doi/10.1103/RevModPhys.76.323}
}

@article{Seshadri1998,
  doi = {10.1021/cm980079v},
  url = {https://doi.org/10.1021/cm980079v},
  year  = {1998},
  month = {aug},
  publisher = {American Chemical Society ({ACS})},
  volume = {10},
  number = {8},
  pages = {2189--2196},
  author = {R. Seshadri and C. Felser and K. Thieme and W. Tremel},
  title = {{Metal-Metal Bonding and Metallic Behavior in Some {ABO}$_2$ Delafossites}},
  journal = {Chem. Mater.}
}

@article{Shannon1971,
  doi = {10.1021/ic50098a011},
  url = {https://doi.org/10.1021/ic50098a011},
  year  = {1971},
  month = {apr},
  publisher = {American Chemical Society ({ACS})},
  volume = {10},
  number = {4},
  pages = {713--718},
  author = {Robert D. Shannon and Donald Burl Rogers and Charles T. Prewitt},
  title = {{Chemistry of noble metal oxides. I. Syntheses and properties of {ABO}$_2$ delafossite compounds}},
  journal = {Inorg. Chem.}
}

@article{Shannon1971-2,
  doi = {10.1021/ic50098a012},
  url = {https://doi.org/10.1021/ic50098a012},
  year  = {1971},
  month = {apr},
  publisher = {American Chemical Society ({ACS})},
  volume = {10},
  number = {4},
  pages = {719--723},
  author = {Robert D. Shannon and Charles T. Prewitt and Donald Burl Rogers},
  title = {{Chemistry of noble metal oxides. {II}. Crystal structures of platinum cobalt dioxide,  palladium cobalt dioxide,  copper iron dioxide,  and silver iron dioxide}},
  journal = {Inorg. Chem.}
}

@article{Shannon1971-3,
  doi = {10.1021/ic50098a013},
  url = {https://doi.org/10.1021/ic50098a013},
  year  = {1971},
  month = {apr},
  publisher = {American Chemical Society ({ACS})},
  volume = {10},
  number = {4},
  pages = {723--727},
  author = {Robert D. Shannon and Donald Burl Rogers and Charles T. Prewitt and Joseph L. Gillson},
  title = {{Chemistry of noble metal oxides. {III}. Electrical transport properties and crystal chemistry of {ABO}$_2$ compounds with the delafossite structure}},
  journal = {Inorg. Chem.}
}

@article{Eyert2008,
  doi = {10.1021/cm703404e},
  url = {https://doi.org/10.1021/cm703404e},
  year  = {2008},
  month = {mar},
  publisher = {American Chemical Society ({ACS})},
  volume = {20},
  number = {6},
  pages = {2370--2373},
  author = {Volker Eyert and Raymond Fr{\'{e}}sard and Antoine Maignan},
  title = {{On the Metallic Conductivity of the Delafossites {PdCoO}$_2$ and {PtCoO}$_2$}},
  journal = {Chem. Mater.}
}

@article{Kota2012,
  doi = {10.1143/jpsj.81.084705},
  url = {https://doi.org/10.1143/jpsj.81.084705},
  year  = {2012},
  month = {aug},
  publisher = {Physical Society of Japan},
  volume = {81},
  number = {8},
  pages = {084705},
  author = {Yohei Kota and Akimasa Sakuma},
  title = {{Relationship between Magnetocrystalline Anisotropy and Orbital Magnetic Moment in $L1_0$-Type Ordered and Disordered Alloys}},
  journal = {J. Phys. Soc. Jpn.}
}

@book{Montalti2006,
  title={{Handbook of photochemistry}},
  author={Montalti, Marco and Credi, Alberto and Prodi, Luca and Gandolfi, M Teresa},
  year={2006},
  publisher={CRC press}
}

@article{1808.05375,
  title = {{Failure of Nielsen-Ninomiya theorem and fragile topology in two-dimensional systems with space-time inversion symmetry: Application to twisted bilayer graphene at magic angle}},
  author = {Ahn, Junyeong and Park, Sungjoon and Yang, Bohm-Jung},
  journal = {Phys. Rev. X},
  volume = {9},
  issue = {2},
  pages = {021013},
  numpages = {26},
  year = {2019},
  month = {Apr},
  publisher = {American Physical Society},
  doi = {10.1103/PhysRevX.9.021013},
  url = {https://link.aps.org/doi/10.1103/PhysRevX.9.021013}
}

@article{TQC,
author = "Barry Bradlyn and L. Elcoro and Jennifer Cano and M. G. Vergniory and Zhijun Wang and C. Felser and M. I. Aroyo and B. Andrei Bernevig",
title = {{Topological quantum chemistry}},
journal = "Nature",
year = "2017",
volume = "547",
pages = "298",
doi = {10.1038/nature23268},
url = {https://doi.org/10.1038/nature23268},
}

@article{Elcoro:ks5574,
  doi = {10.1107/s1600576717011712},
  url = {https://doi.org/10.1107/s1600576717011712},
  year  = {2017},
  month = {sep},
  publisher = {International Union of Crystallography ({IUCr})},
  volume = {50},
  number = {5},
  pages = {1457--1477},
  author = {Luis Elcoro and Barry Bradlyn and Zhijun Wang and Maia G. Vergniory and Jennifer Cano and Claudia Felser and B. Andrei Bernevig and Danel Orobengoa and Gemma de la Flor and Mois I. Aroyo},
  title = {{Double crystallographic groups and their representations on the Bilbao Crystallographic Server}},
  journal = {J. Appl. Crystallogr.}
}

@article{GrafPorta_BBC,
  doi = {10.1007/s00220-013-1819-6},
  url = {https://doi.org/10.1007/s00220-013-1819-6},
  year  = {2013},
  month = {oct},
  publisher = {Springer Nature},
  volume = {324},
  number = {3},
  pages = {851--895},
  author = {Gian Michele Graf and Marcello Porta},
  title = {{Bulk-Edge Correspondence for Two-Dimensional Topological Insulators}},
  journal = {Commun. Math. Phys.}
}

@article{Sato_1,
  title = {{Topology of crystalline insulators and superconductors}},
  author = {Shiozaki, Ken and Sato, Masatoshi},
  journal = {Phys. Rev. B},
  volume = {90},
  issue = {16},
  pages = {165114},
  numpages = {41},
  year = {2014},
  month = {Oct},
  publisher = {American Physical Society},
  doi = {10.1103/PhysRevB.90.165114},
  url = {https://link.aps.org/doi/10.1103/PhysRevB.90.165114}
}

@article{Cano_BEBRs,
  title = {{Building blocks of topological quantum chemistry: Elementary band representations}},
  author = {Cano, Jennifer and Bradlyn, Barry and Wang, Zhijun and Elcoro, L. and Vergniory, M. G. and Felser, C. and Aroyo, M. I. and Bernevig, B. Andrei},
  journal = {Phys. Rev. B},
  volume = {97},
  issue = {3},
  pages = {035139},
  numpages = {20},
  year = {2018},
  month = {Jan},
  publisher = {American Physical Society},
  doi = {10.1103/PhysRevB.97.035139},
  url = {https://link.aps.org/doi/10.1103/PhysRevB.97.035139}
}

@article{PhysRevB.84.075119,
  title = {{Equivalent expression of ${\mathbb{Z}}_{2}$ topological invariant for band insulators using the non-Abelian Berry connection}},
  author = {Yu, Rui and Qi, Xiao Liang and Bernevig, Andrei and Fang, Zhong and Dai, Xi},
  journal = {Phys. Rev. B},
  volume = {84},
  issue = {7},
  pages = {075119},
  numpages = {12},
  year = {2011},
  month = {Aug},
  publisher = {American Physical Society},
  doi = {10.1103/PhysRevB.84.075119},
  url = {https://link.aps.org/doi/10.1103/PhysRevB.84.075119}
}

@article{PhysRevB.83.035108,
  title = {{Wannier representation of ${\mathbb{Z}}_{2}$ topological insulators}},
  author = {Soluyanov, Alexey A. and Vanderbilt, David},
  journal = {Phys. Rev. B},
  volume = {83},
  issue = {3},
  pages = {035108},
  numpages = {11},
  year = {2011},
  month = {Jan},
  publisher = {American Physical Society},
  doi = {10.1103/PhysRevB.83.035108},
  url = {https://link.aps.org/doi/10.1103/PhysRevB.83.035108}
}

@article{PhysRevLett.99.226604,
  title = {{Evolution of the Spin Hall Effect in {Pt} Nanowires: Size and Temperature Effects}},
  author = {Vila, Laurent and Kimura, Takashi and Otani, YoshiChika},
  journal = {Phys. Rev. Lett.},
  volume = {99},
  issue = {22},
  pages = {226604},
  numpages = {4},
  year = {2007},
  month = {Nov},
  publisher = {American Physical Society},
  doi = {10.1103/PhysRevLett.99.226604},
  url = {https://link.aps.org/doi/10.1103/PhysRevLett.99.226604}
}

@article{Kushwaha2015,
  doi = {10.1126/sciadv.1500692},
  url = {https://doi.org/10.1126/sciadv.1500692},
  year  = {2015},
  month = {oct},
  publisher = {American Association for the Advancement of Science ({AAAS})},
  volume = {1},
  number = {9},
  pages = {e1500692--e1500692},
  author = {P. Kushwaha and V. Sunko and P. J. W. Moll and L. Bawden and J. M. Riley and N. Nandi and H. Rosner and M. P. Schmidt and F. Arnold and E. Hassinger and T. K. Kim and M. Hoesch and A. P. Mackenzie and P. D. C. King},
  title = {{Nearly free electrons in a 5d delafossite oxide metal}},
  journal = {Sci. Adv.}
}

@article{PhysRevLett.95.226801,
  title = {{Quantum Spin Hall Effect in Graphene}},
  author = {Kane, C. L. and Mele, E. J.},
  journal = {Phys. Rev. Lett.},
  volume = {95},
  issue = {22},
  pages = {226801},
  numpages = {4},
  year = {2005},
  month = {Nov},
  publisher = {American Physical Society},
  doi = {10.1103/PhysRevLett.95.226801},
  url = {https://link.aps.org/doi/10.1103/PhysRevLett.95.226801}
}

@article{PhysRevLett.100.096401,
  title = {{Intrinsic Spin Hall Effect in Platinum: First-Principles Calculations}},
  author = {Guo, G. Y. and Murakami, S. and Chen, T.-W. and Nagaosa, N.},
  journal = {Phys. Rev. Lett.},
  volume = {100},
  issue = {9},
  pages = {096401},
  numpages = {4},
  year = {2008},
  month = {Mar},
  publisher = {American Physical Society},
  doi = {10.1103/PhysRevLett.100.096401},
  url = {https://link.aps.org/doi/10.1103/PhysRevLett.100.096401}
}

@article{Soluyanov:cn,
  doi = {10.1038/nature15768},
  url = {https://doi.org/10.1038/nature15768},
  year  = {2015},
  month = {nov},
  publisher = {Springer Nature America,  Inc},
  volume = {527},
  number = {7579},
  pages = {495--498},
  author = {Alexey A. Soluyanov and Dominik Gresch and Zhijun Wang and QuanSheng Wu and Matthias Troyer and Xi Dai and B. Andrei Bernevig},
  title = {{Type-{II} Weyl semimetals}},
  journal = {Nature}
}

@article{FuKane_inversion,
  title = {{Topological insulators with inversion symmetry}},
  author = {Fu, Liang and Kane, C. L.},
  journal = {Phys. Rev. B},
  volume = {76},
  issue = {4},
  pages = {045302},
  numpages = {17},
  year = {2007},
  month = {Jul},
  publisher = {American Physical Society},
  doi = {10.1103/PhysRevB.76.045302},
  url = {https://link.aps.org/doi/10.1103/PhysRevB.76.045302}
}

@article{Bradlyn_WilC3,
  title = {{Disconnected elementary band representations, fragile topology, and Wilson loops as topological indices: An example on the triangular lattice}},
  author = {Bradlyn, Barry and Wang, Zhijun and Cano, Jennifer and Bernevig, B. Andrei},
  journal = {Phys. Rev. B},
  volume = {99},
  issue = {4},
  pages = {045140},
  numpages = {13},
  year = {2019},
  month = {Jan},
  publisher = {American Physical Society},
  doi = {10.1103/PhysRevB.99.045140},
  url = {https://link.aps.org/doi/10.1103/PhysRevB.99.045140}
}

@article{BouhonSlager_1,
  title = {{Wilson loop approach to fragile topology of split elementary band representations and topological crystalline insulators with time-reversal symmetry}},
  author = {Bouhon, Adrien and Black-Schaffer, Annica M. and Slager, Robert-Jan},
  journal = {Phys. Rev. B},
  volume = {100},
  issue = {19},
  pages = {195135},
  numpages = {27},
  year = {2019},
  month = {Nov},
  publisher = {American Physical Society},
  doi = {10.1103/PhysRevB.100.195135},
  url = {https://link.aps.org/doi/10.1103/PhysRevB.100.195135}
}

@article{Teo_mirror_Z2,
  title = {{Surface states and topological invariants in three-dimensional topological insulators: Application to {${\text{Bi}}_{1\ensuremath{-}x}{\text{Sb}}_{x}$}}},
  author = {Teo, Jeffrey C. Y. and Fu, Liang and Kane, C. L.},
  journal = {Phys. Rev. B},
  volume = {78},
  issue = {4},
  pages = {045426},
  numpages = {15},
  year = {2008},
  month = {Jul},
  publisher = {American Physical Society},
  doi = {10.1103/PhysRevB.78.045426},
  url = {https://link.aps.org/doi/10.1103/PhysRevB.78.045426}
}

@article{Usui2018,
  author = {Usui, H. and Ochi, M. and Kitamura, S. and Oka, T. and Ogura, D. and Rosner, H. and Haverkort, M. W.
  and Sunko, V. and King, P. D. C. and Mackenzie, A. and Kuroki, K.},
  title = {{Hidden Kagome-lattice picture and origin of high conductivity in delafossite {PtCoO}$_2$}},
  journal = {Phys. Rev. Mater.},
  volume = {3},
  pages = {045002},
  year = {2019},
  doi = {10.1103/PhysRevMaterials.3.045002}
}

@article{Tanaka2008,
  author = {Tanaka, T. and Kontani, H. and Naito, M. and Naito, T. and Hirashima, D. S. and Yamada, K. and Inoue, J.},
  title = {{Intrinsic spin Hall effect and orbital Hall effect in $4d$ and $5d$ transition metals}},
  journal = {Phys. Rev. B},
  volume = {77},
  pages = {165117},
  year = {2008},
  doi = {10.1103/PhysRevB.77.165117}
}

@article {Mollaac8385,
  doi = {10.1126/science.aac8385},
  url = {https://doi.org/10.1126/science.aac8385},
  year  = {2016},
  month = {feb},
  publisher = {American Association for the Advancement of Science ({AAAS})},
  volume = {351},
  number = {6277},
  pages = {1061--1064},
  author = {P. J. W. Moll and P. Kushwaha and N. Nandi and B. Schmidt and A. P. Mackenzie},
  title = {{Evidence for hydrodynamic electron flow in {PdCoO}2}},
  journal = {Science}
}

@article{Hicks2012,
  author = {Hicks, C. W. and Gibbs, A. S. and Mackenzie, A. P. and Takatsu, H. and Maeno, Y. and Yelland, E. A.},
  title = {{Quantum Oscillations and High Carrier Mobility in the Delafossite {PdCoO}$_2$}},
  journal = {Phys. Rev. Lett.},
  volume = {109},
  pages = {116401},
  year = {2012},
  doi = {10.1103/PhysRevLett.109.116401}
}

@article{Daou2015,
  title = {{Large anisotropic thermal conductivity of the intrinsically two-dimensional metallic oxide {PdCoO}$_2$}},
  author = {Daou, Ramzy and Fr{\'e}sard, Raymond and H{\'e}bert, Sylvie and Maignan, Antoine},
  journal = {Phys. Rev. B},
  volume = {91},
  issue = {4},
  pages = {041113(R)},
  numpages = {5},
  year = {2015},
  month = {Jan},
  publisher = {American Physical Society},
  doi = {10.1103/PhysRevB.91.041113},
  url = {https://link.aps.org/doi/10.1103/PhysRevB.91.041113}
}

@article{Takatsu2013,
  author = {Takatsu, H. and Ishikawa, J. J. and Yonezawa, S. and Yoshino, H. and Shishidou, T. and Oguchi, T. and Murata, K. and Maeno, Y.},
  title = {{Extremely Large Magnetoresistance in the Nonmagnetic Metal {PdCoO}$_2$}},
  journal = {Phys. Rev. Lett.},
  volume = {111},
  pages = {056601},
  year = {2013},
  doi = {10.1103/PhysRevLett.111.056601}
}

@article{Nandi2018,
  author = {Nandi, N. and Scaffidi, T. and Kushwaha, P. and Khim, S. and Barber, M. E. and Sunko, V. and Mazzola, F. and King, P. D. C. and Rosner, H. and Moll, P. J. W. and K{\"o}nig, M. and Moore, J. E. and Hartnoll, S. and Mackenzie, A. P.},
  title = {{Unconventional magneto-transport in ultrapure {PdCoO}$_2$ and {PtCoO}$_2$}},
  journal = {npj Quantum Mater.},
  volume = {3},
  pages = {66},
  year = {2018},
  doi = {10.1038/s41535-018-0138-8}
}

@article{Bachmann2019,
  author = {Bachmann, M. D. and Sharpe, A. L. and Barnard, A. W. and Putzke, C. and K{\"o}nig, M. and Khim, S. and Goldhaber-Gordon, D. and Mackenzie, A. P. and Moll, P. J. W.},
  title = {{Super-geometric electron focusing on the hexagonal Fermi surface of {PdCoO}$_2$}},
  journal = {Nat. Commun.},
  volume = {10},
  pages = {5081},
  year = {2019},
  doi = {10.1038/s41467-019-13020-9}
}

@article{MackenzieReview,
  doi = {10.1088/1361-6633/aa50e5},
  url = {https://doi.org/10.1088/1361-6633/aa50e5},
  year  = {2017},
  month = {jan},
  publisher = {{IOP} Publishing},
  volume = {80},
  number = {3},
  pages = {032501},
  author = {A P Mackenzie},
  title = {{The properties of ultrapure delafossite metals}},
  journal = {Rep. Prog. Phys.}
}

@article{Sinova04,
  title = {{Universal Intrinsic Spin Hall Effect}},
  author = {Sinova, Jairo and Culcer, Dimitrie and Niu, Q. and Sinitsyn, N. A. and Jungwirth, T. and MacDonald, A. H.},
  journal = {Phys. Rev. Lett.},
  volume = {92},
  issue = {12},
  pages = {126603},
  numpages = {4},
  year = {2004},
  month = {Mar},
  publisher = {American Physical Society},
  doi = {10.1103/PhysRevLett.92.126603},
  url = {https://link.aps.org/doi/10.1103/PhysRevLett.92.126603}
}

@article {Murakami1348,
  doi = {10.1126/science.1087128},
  url = {https://doi.org/10.1126/science.1087128},
  year  = {2003},
  month = {sep},
  publisher = {American Association for the Advancement of Science ({AAAS})},
  volume = {301},
  number = {5638},
  pages = {1348--1351},
  author = {S. Murakami},
  title = {{Dissipationless Quantum Spin Current at Room Temperature}},
  journal = {Science}
}

@article{Guo2022,
  title = {{Quasi-symmetry-protected topology in a semi-metal}},
  author = {Guo, Chunyu and Hu, Lunhui and Putzke, Carsten and Diaz, Jonas and Huang, Xiangwei and Manna, Kaustuv and Fan, Feng-Ren and Shekhar, Chandra and Sun, Yan and Felser, Claudia and Liu, Chaoxing and Bernevig, B. Andrei and Moll, Philip J. W.},
  journal = {Nat. Phys.},
  volume = {18},
  pages = {813--818},
  year = {2022},
  doi = {10.1038/s41567-022-01604-0}
}

@article{Zhang2025,
  title = {{Topological charge quadrupole protected by spin-orbit U(1) quasi-symmetry in antiferromagnet NdBiPt}},
  author = {Zhang, Ao and Chen, Xiaobing and Li, Jiayu and Liu, Pengfei and Liu, Yuntian and Liu, Qihang},
  journal = {Newton},
  volume = {1},
  pages = {100010},
  year = {2025},
  doi = {10.1016/j.newton.2025.100010}
}

\end{document}